\documentclass[conference]{IEEEtran}
\IEEEoverridecommandlockouts
\usepackage{cite}
\usepackage{amsmath,amssymb,amsfonts}
\usepackage{algorithmic}
\usepackage{graphicx}
\usepackage{textcomp}
\usepackage{xcolor}
\usepackage[letterpaper,top=72pt,left=54pt,right=54pt,bottom=54pt]{geometry}

\def\BibTeX{{\rm B\kern-.05em{\sc i\kern-.025em b}\kern-.08em
    T\kern-.1667em\lower.7ex\hbox{E}\kern-.125emX}}
\begin{document}

\title{Leveraging Quantum Game Readouts in Reservoir Computing for Robust Photovoltaic Output Forecasting\\

\thanks{This research has been supported by the project “A catalyst for EuropeaN ClOUd Services in the era of data spaces, high-performance and edge computing (NOUS)”, Grant Agreement Number 101135927. Funded by the European Union’s HORIZON-CL4-2023-DATA-01 call.}
}

\author{
   \IEEEauthorblockN{
      Georgios D. Varsamis\IEEEauthorrefmark{1}\IEEEauthorrefmark{2}, Ioannis Liliopoulos\IEEEauthorrefmark{1}\IEEEauthorrefmark{2}, Konstantinos Rallis\IEEEauthorrefmark{1}\IEEEauthorrefmark{2}, Evangelos Tsipas\IEEEauthorrefmark{1}\IEEEauthorrefmark{2},\\ Ioannis G. Karafyllidis\IEEEauthorrefmark{1}, Georgios Ch. Sirakoulis\IEEEauthorrefmark{1} and Panagiotis Dimitrakis\IEEEauthorrefmark{2}
   }
    \IEEEauthorblockA{
        \IEEEauthorrefmark{1} Department of Electrical and Computer Engineering, Democritus University of Thrace, Xanthi, Greece \\
        \IEEEauthorrefmark{2} National Centre for Scientific Research ``Demokritos'', Athens, Greece \\
    }
}

\IEEEaftertitletext{\vspace{-1\baselineskip}}

\maketitle

\begin{abstract}
Accurate renewable energy forecasting is complicated by the unpredictable and complex dynamics of weather systems. While classical Reservoir Computing mitigates the computational costs associated with training standard recurrent neural networks, its predictive performance remains fundamentally bounded by the linear separability of the reservoir's temporal states. To address this limitation, this paper proposes a hybrid quantum-classical architecture that pairs dual, parallel classical reservoirs for temporal state extraction with a novel Quantum Kernel Ridge Regression readout. The quantum readout is driven by a Quantum Game-based feature map, where the classical temporal features are cast as independent players that apply data-driven strategy gates to a shared, entangled quantum state. By projecting the temporal dynamics into a high-dimensional quantum Hilbert space, the model naturally captures complex, non-linear interference patterns that both classical linear and standard non-linear kernel readouts struggle to map effectively. Empirical evaluations conducted on a real-world solar energy production dataset across multiple temporal distribution splits confirm that the proposed quantum-enhanced model delivers higher predictive accuracy compared to both standard linear and classical Radial Basis Function (RBF) baselines. Furthermore, the quantum framework successfully smooths out the chaotic initialization instability that typically hinders classical reservoir computing.
\end{abstract}

\linespread{0.975}\selectfont
\section{Introduction}
The accurate forecasting of renewable energy output, such as solar inverter energy or power, is a notoriously difficult task due to the high volatility and non-linear temporal dynamics of weather systems~\cite{chatziagorakis2016enhancement, chatziagorakis2014application}. Recurrent Neural Networks (RNNs) are frequently deployed for such tasks; however, they suffer from high computational training costs and gradients\cite{b1,b2}. Reservoir Computing (RC), mitigates these issues by utilizing a fixed, randomly initialized recurrent layer (the reservoir) and only training a linear readout layer \cite{b3,b4}.

While classical $L_2$-regularized linear regression (Ridge Regression) is the standard readout mechanism for RC, the performance of the model is inherently bounded by the classical linear separability of the reservoir's temporal states \cite{b5}. Recently, Quantum Machine Learning (QML) has shown promise in projecting classical data into high-dimensional Hilbert spaces to capture complex correlations \cite{b6,b7,b8}.

Inspired by the hybrid architecture proposed by Liliopoulos et al.\cite{b9}, this study utilizes dual, parallel classical reservoirs to extract temporal dynamics, which are subsequently processed by a Quantum Ridge Regression readout layer~\cite{rallis2509interfacing}. To project these classical states into a higher-dimensional space, we model our quantum feature map on a Quantum Game-based circuit \cite{b10, b11, b12}. Quantum Game Theory extends classical game mechanics by allowing participants to interact utilizing quantum resources, such as superposition and entanglement~\cite{varsamis2025proxy}. Within our predictive framework, the temporal features extracted by the classical reservoirs are modeled as independent "players". Rather than processing these features through standard neural network weights, each "player" applies a data-driven "strategy", represented by parameterized local quantum gates, to a shared, entangled quantum state.

By framing the feature encoding as a quantum game that utilizes targeted strategy gates and entanglement operations, the circuit naturally captures complex, non-linear correlations among the temporal variables that classical architectures struggle to identify. Through rigorous benchmarking against both linear and kernel-based classical Ridge baselines across multiple temporal splits, we demonstrate that the proposed quantum-enhanced model consistently achieves superior predictive accuracy and robust stability.

\section{Data and experimental setup}
The empirical dataset consists of real-world solar energy generation metrics, sampled at a 15-minute temporal resolution spanning from January 1, 2023, to November 14, 2024, as provided by the Public Power Corporation (PPC) for one of their PV plants in Greece, with rated capacity of $\sim 2.6MW$. The predictive target variable is the average alternating current (AC) energy output of the solar inverters. To effectively capture the underlying environmental and temporal dynamics, the models utilize a nine-dimensional feature space comprising: a lagged autoregressive energy component, global inclined irradiance, solar insolation, ambient temperature, and wind speed. Furthermore, cyclical temporal embeddings, specifically, sinusoidal and cosinusoidal transformations of the hour and day of the week, are integrated to encode periodic temporal patterns.

To rigorously assess the stability and generalization capabilities of the models across varied temporal conditions and distribution shifts, the corresponding data was partitioned into five distinct chronological splits. Because standard cross-validation cannot be applied to time-series data due to temporal dependencies, we employed an out-of-sample blocked validation strategy. For each split, a contiguous block of historical data was used to train the readout layer, and the model was evaluated on a strictly forward-looking forecasting horizon to prevent data leakage. During the testing phase, an open-loop evaluation approach was utilized; at each 15-minute interval, the model performed a rolling 15-minute-ahead forecast utilizing true historical weather conditions and a 1-hour lagged energy state, accurately reflecting real-time short-term smart grid monitoring conditions. Deliberate gaps were introduced between certain splits to ensure the models were evaluated across distinct seasonal periods and operational conditions. The specific index ranges and sample sizes for the training and testing sets are detailed in Table \ref{tab-1}.

\begin{table}[htbp]
\linespread{1.0}\selectfont
\caption{Time-Series Data Splits}
\begin{center}
\begin{tabular}{|c|c|c|c|c|}
\hline
\textbf{Split}&\multicolumn{2}{|c|}{\textbf{Training Set}}&\multicolumn{2}{|c|}{\textbf{Testing Set}} \\ 
\cline{2-5} 
\textbf{ID} & \makebox[1.9cm][c]{\textbf{\textit{Indices}}} & \makebox[0.9cm][c]{\textbf{\textit{Size}}} & \makebox[1.9cm][c]{\textbf{\textit{Indices}}} & \makebox[0.9cm][c]{\textbf{\textit{Size$^{\mathrm{a}}$}}} \\
\hline
0 & 0 -- 2,999 & 3,000 & 3,000 -- 3,199 & 200 \\
\hline
1 & 8,000 -- 11,999 & 4,000 & 12,000 -- 12,199 & 200 \\
\hline
2 & 20,000 -- 22,999 & 3,000 & 23,000 -- 23,199 & 200 \\
\hline
3 & 30,000 -- 32,999 & 3,000 & 33,000 -- 33,199 & 200 \\
\hline
4 & 58,000 -- 60,999 & 3,000 & 61,000 -- 61,199 & 200 \\
\hline
\multicolumn{5}{p{7.8cm}}{$^{\mathrm{a}}$A test size of 200 intervals represents a 50-hour evaluation window, over which the model performs rolling 15-minute-ahead predictions updated with actual system states.}
\end{tabular}
\label{tab-1}
\end{center}
\end{table}

For each respective split, 15 independent trials were executed. Prior to model training, all input features and target variables were standardized to ensure zero mean and unit variance.

\section{Model formulation}
\begin{figure}[htbp]
\includegraphics[width=\columnwidth, height=3cm, keepaspectratio]{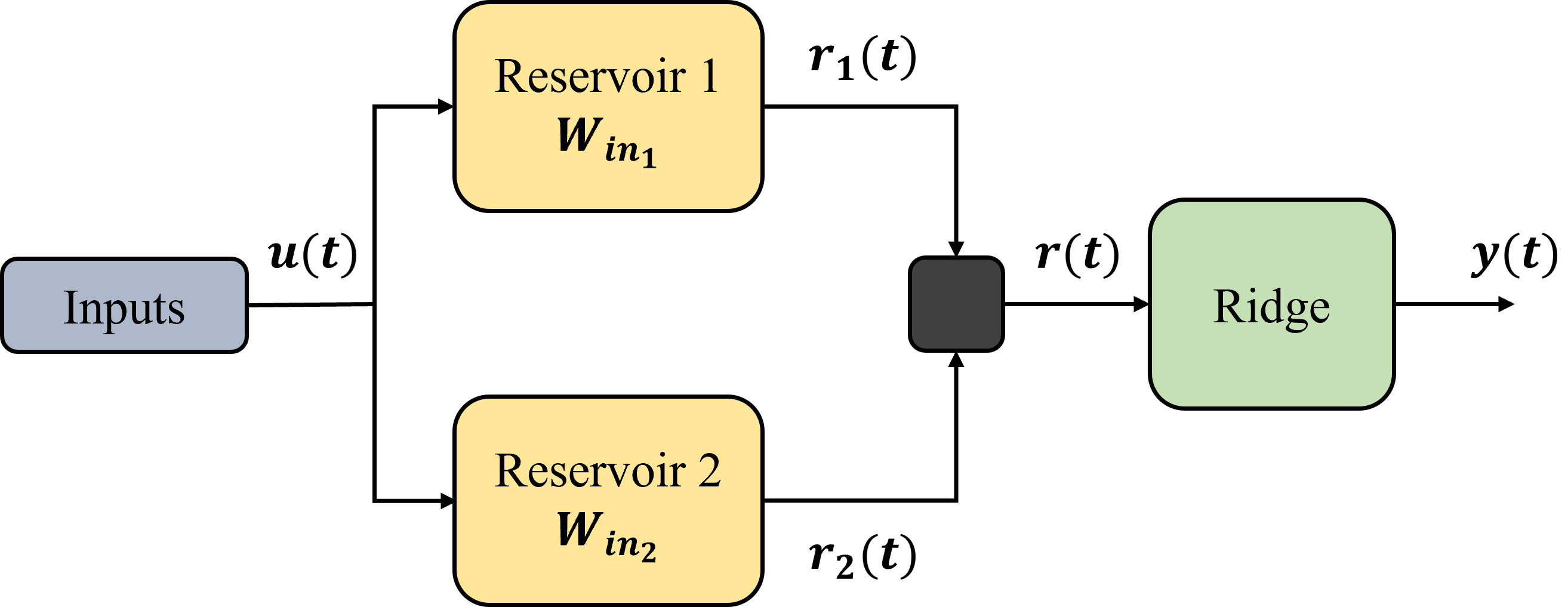}
\caption{Structure of the model.}
\label{fig-1}
\end{figure}

The proposed predictive architecture operates in three sequential stages: (i) non-linear temporal state extraction via dual parallel classical reservoirs, (ii) quantum embedding using a Quantum Game based feature map, and (iii) a Quantum Kernel Ridge regression readout. The structure of the model is illustrated in Fig.~\ref{fig-1}. 

\subsection{Classical state extraction}
To capture the temporal dynamics of the input sequence without the gradient-related training costs of standard RNNs, we employ a distributed Echo State Network (ESN) configuration \cite{b13}.
Let the multivariate input sequence at time $t$ be defined as $u(t) \in \mathbb{R}^{N_{in}}$, where $N_{in} = 9$ represents the distinct environmental and temporal features. The input is processed in parallel by an ensemble of two independent sub-reservoirs ($k \in \{1, 2\}$). The state $r_k(t) \in \mathbb{R}^{N_{res}}$ of the $k$-th sub-reservoir, containing $N_{res} = 5$ units, is updated according to the leaky-integrator equation, given by \eqref{eq-1}:
\begin{equation}
r_k(t) = (1 - a)r_k(t-1) + a \tanh(W_{in,k} u(t) + W_{res,k} r_k(t-1))
\label{eq-1}
\end{equation}
where: $a \in (0, 1]$ is the leak rate, controlling the memory timescale of the reservoir.  $W_{in,k} \in \mathbb{R}^{N_{res} \times N_{in}}$ is the random, dense input weight matrix. $W_{res,k} \in \mathbb{R}^{N_{res} \times N_{res}}$ is the random, sparse recurrent weight matrix scaled by a specific spectral radius. Finally,  $\tanh$ serves as the non-linear element-wise activation function.

To form the final extended temporal feature vector, the output states from the parallel sub-reservoirs are horizontally concatenated. This produces a single state vector $r(t) \in \mathbb{R}^{N_q}$ for each time step, as expressed in \eqref{eq-2}, where the dimension is fixed at $N_q = 10$ in accordance with the scalability analysis of quantum game operators detailed in \cite{b11}.

\begin{equation}
r(t) = [r_1(t) \parallel r_2(t)]
\label{eq-2}
\end{equation}

\subsection{Quantum games based feature map}
\begin{figure}[htbp]
\centering
\includegraphics[width=0.8\columnwidth, height=4cm, keepaspectratio]{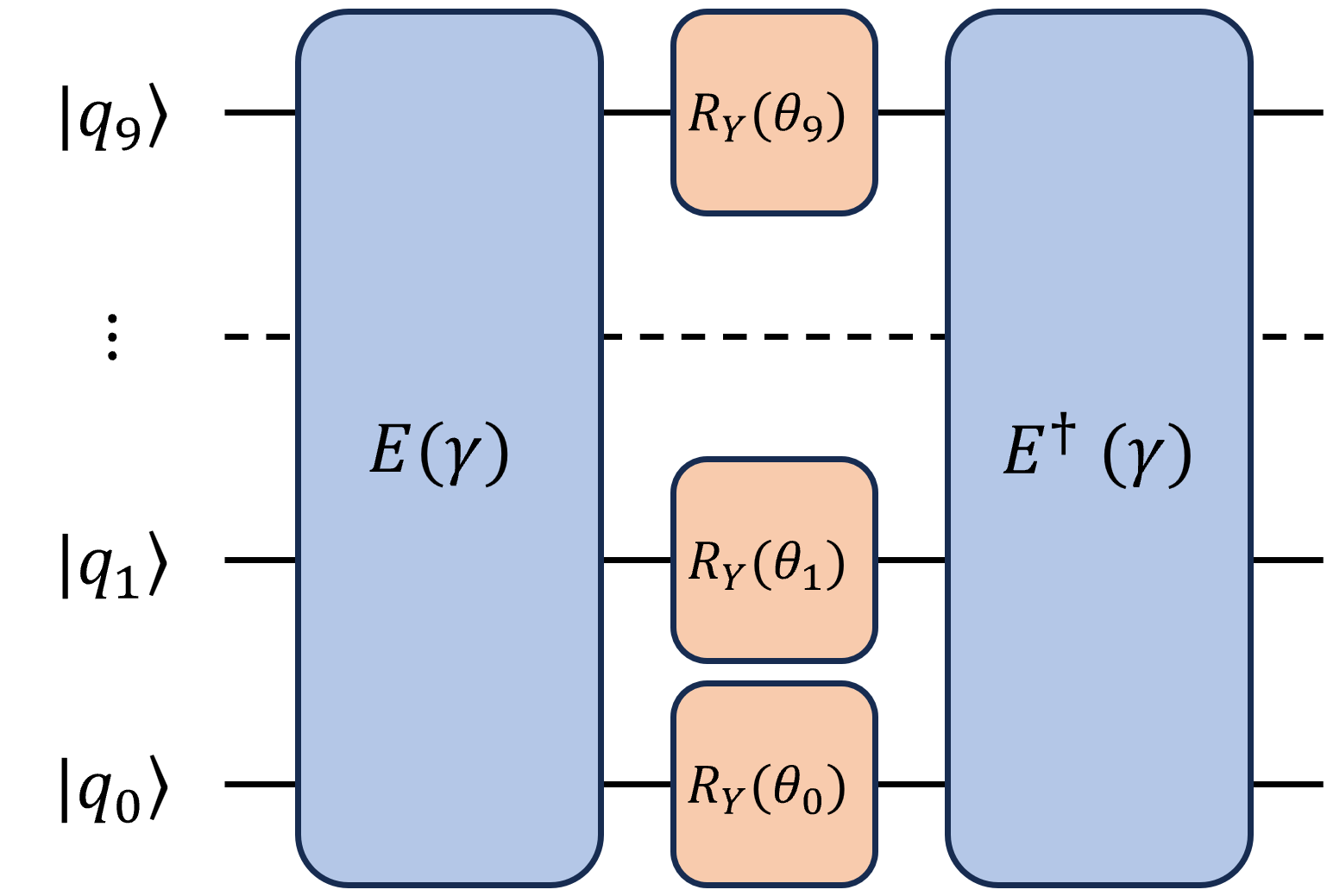}
\caption{Quantum games based feature mapping circuit.}
\label{fig-2}
\end{figure}

In standard classical configurations, the readout mechanism relies either on a linear weight matrix $W_{out}$ to map $r(t)$ directly to the target variable, or on classical kernel methods (such as RBF) to introduce non-linearity. To transcend the representational limits of these classical frameworks, we instead map the classical state vector $r(t)$ into a high-dimensional quantum Hilbert space. This is achieved via a parameterized quantum game based circuit presented in Fig.~\ref{fig-2}.

In this quantum game configuration, each encoded feature acts as an independent "player" applying local strategies on a shared, entangled resource. For our 10-dimensional state vector $r(t)$, we initialize a $10$-qubit system in the ground state $\vert{}0\rangle^{\otimes 10}$.
A parameterized multi-qubit entanglement operator $E(\gamma)$, referred to as the entanglement operator, is applied to the initial state, where $\gamma\in[0, \pi/2]$ determines the entanglement strength.
To implement this entanglement operator, we utilize the efficient 'pairwise' configuration introduced by Varsamis et al. \cite{b11}, chosen specifically for its highly scalable circuit depth and preservation of state fidelity. As defined in~\eqref{eq-3}, we set $\gamma\ = \pi/2$ to establish a maximally entangled system.

\begin{equation}
E(\gamma) = \exp\left(-i\frac{\gamma}{2} \sum_{i=0}^{N_q-3} X_{i+2} \otimes X_i\right)
\label{eq-3}
\end{equation}

The features of the classical reservoirs  are encoded through localized strategy gates $S(r(t))$. These are represented by independent single-qubit Pauli-Y rotations ($R_Y$), where the rotation angle $\theta$ for the $i$-th qubit, is dictated by the $i$-th element of $r(t)$. The localized strategy operator is defined in ~\eqref{eq-4}.

\begin{equation}
S(r(t)) = \bigotimes_{i=0}^{N_q-1} R_Y(r_i(t))
\label{eq-4}
\end{equation}

Finally, by applying the inverse of the initial entanglement operator, $E^\dagger(\gamma)$, to comply with the quantum games formulation, ~\eqref{eq-5} describes the resulting data-dependent quantum state.

\begin{equation}
\vert{}\psi(r(t))\rangle = E^\dagger(\gamma) S(r(t)) E(\gamma) \vert{}0\rangle^{\otimes N_q}
\label{eq-5}
\end{equation}

By framing the independent data-encoding rotations between an entangling operator and its inverse, this QG-based approach captures complex, highly non-linear interference patterns among the temporal features that are inaccessible to classical state extraction.

\subsection{Quantum kernel ridge readout}
Since the quantum games circuit projects the classical states into a quantum Hilbert space, we compute the readout in the dual space utilizing Kernel Ridge Regression. We utilize the Fidelity Statevector Kernel \cite{b14, b15}, which measures the quantum similarity (transition probability) between two temporal states $r(t_i)$ and $r(t_j)$ given by ~\eqref{eq-6}:

\begin{equation}
K(t_i, t_j) = \vert{}\langle \psi(r(t_i)) \vert{} \psi(r(t_j)) \rangle\vert{}^2
\label{eq-6}
\end{equation}

Given the training kernel matrix $K_{train}$ evaluated over $M$ training samples, the optimal weights $\alpha \in \mathbb{R}^M$ are obtained by solving the linear system of ~\eqref{eq-7},

\begin{equation}
(K_{train} + \lambda I)\alpha = Y_{train}
\label{eq-7}
\end{equation}
where $I$ is the identity matrix, $Y_{train}$ is the vector of target inverter AC energy outputs, and $\lambda=10^{-3}$ acts as the regularization parameter to prevent overfitting and ensure matrix invertibility. 

During the inference phase, the continuous energy output for a new, unseen temporal state $r(t_{test})$ is predicted by evaluating its quantum fidelity with respect to all training states as follows:

\begin{equation}
\hat{y}(t_{test}) = \sum_{i=1}^{M} \alpha_i K(t_i, t_{test})
\label{eq-8}
\end{equation}

Through this formulation, the readout relies purely on the inner products of the quantum states rather than classical linear separability, enabling highly stable predictions even under volatile temporal distribution shifts.

\section{Results and discussion}
To empirically validate the proposed architecture, we evaluated the models using two standard regression metrics: the Coefficient of Determination ($R^2$) and the Mean Squared Error (MSE). Because classical Reservoir Computing relies on randomly initialized weight matrices, model performance can be highly sensitive to the initial seed. To rigorously test the robustness of the readout mechanisms against both initialization variance and temporal distribution shifts, the dataset was partitioned into five sequential splits. Across these splits, 15 independent runs were executed, allowing us to capture the mean performance and standard deviation for each approach. We benchmark the quantum model against two classical configurations: a standard linear Ridge regression ($\alpha = 10^{-3}$) and an RBF-based Kernel Ridge regression ($\alpha = 1.0$, $\gamma = 0.1$), ensuring a rigorous comparison against both linear and non-linear classical state mappings. 

\subsection{Per-split predictive accuracy}

\begin{figure}[htbp]
\includegraphics[width=\columnwidth]{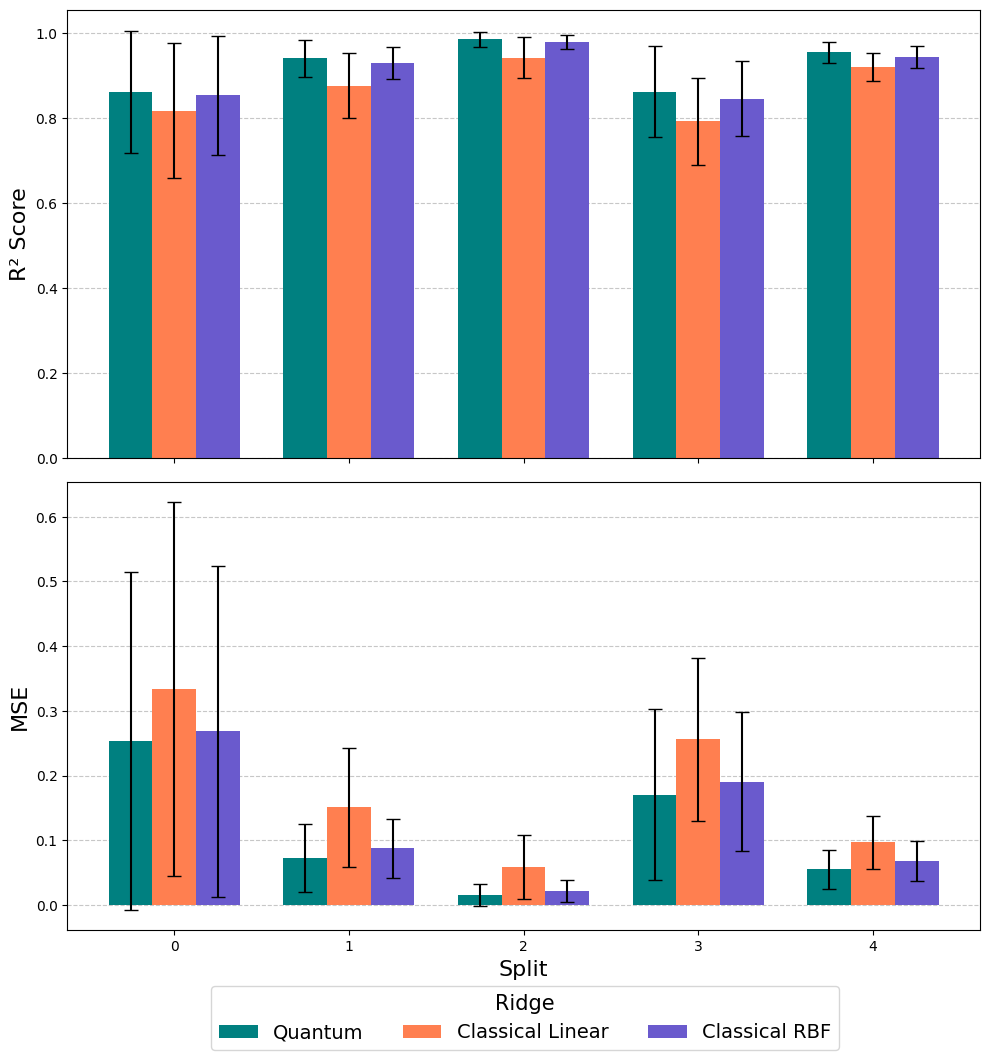}
\caption{Per split $R^2$ scores and MSE for the Quantum Ridge (teal) and Classical Ridge, Linear (coral) and RBF (purple).}
\label{fig-3}
\end{figure}

Fig. ~\ref{fig-3} illustrates the mean $R^2$ scores and MSE for the Quantum Ridge and both Classical Ridge readouts (Linear and kernel based) across the five distinct time-series splits. 

The empirical data demonstrates the strong performance of the Quantum Ridge model across all evaluated temporal segments. In terms of predictive accuracy, the Quantum model consistently achieves a higher mean $R^2$ score than both its linear and non-linear classical counterparts. This advantage is particularly pronounced against the standard Classical Linear ESN which struggles to maintain a high correlation with the target inverter AC energy output. While the Classical RBF kernel noticeably improves upon the linear baseline, it still falls short of the Quantum model's accuracy. Correspondingly, the Quantum model achieves a strictly lower Mean Squared Error across all splits, indicating that the predicted energy values deviate significantly less from the ground truth. Crucially, the error bars in Fig. ~\ref{fig-3}, representing $\pm 1$ standard deviation, highlight a fundamental difference in model stability. The Classical Linear readout generally exhibits substantial performance variance depending on the random initialization of the reservoir,  where the MSE standard deviation spans the highest erratic bounds. Although the Classical RBF readout mitigates some of the severe instability seen in the linear model, the Quantum Ridge readout still demonstrates competitive or superior robustness in the majority of temporal splits. While initialization variance is not entirely eliminated in all edge cases (such as Splits 0 and 3), projecting the temporal states into the quantum Hilbert space via the Quantum Game-based feature map captures complex dynamics highly effectively and smooths out much of the chaotic variance that limits classical reservoirs.

\subsection{Aggregated performance and initialization stability}

\begin{figure}[htbp]
\includegraphics[width=\columnwidth]{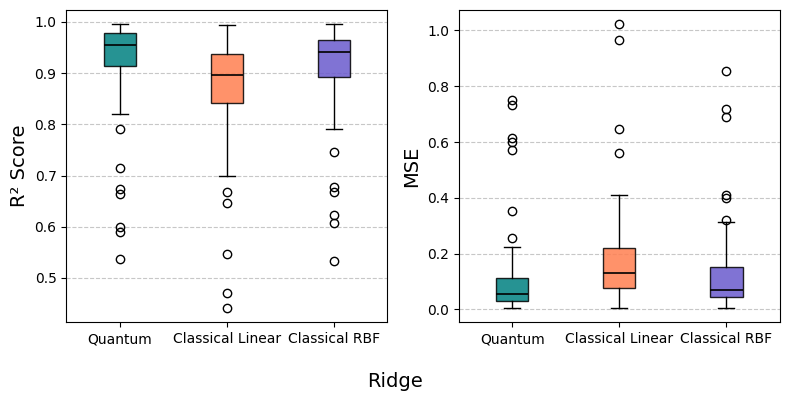}
\caption{Aggregated $R^2$ scores and MSE for the Quantum Ridge (teal) and Classical Ridge, Linear (coral) and RBF (purple).}
\label{fig-4}
\end{figure}

To further quantify the overall stability of the hybrid architecture, we analyzed the aggregated distribution of the metrics across all 15 experimental runs. Fig.~\ref{fig-4} presents the box plot distributions for the overall $R^2$ and MSE scores.

The aggregated distributions confirm that the Quantum Ridge model maintains a high performance baseline while enhancing overall stability, particularly in minimizing expected error. The median $R^2$ score for the Quantum approach sits at approximately 0.95, which is closely matched by the Classical RBF kernel (median $\approx$ 0.94), with both outperforming the standard Classical Linear model (median $\approx$ 0.90). A key advantage of the Quantum model is its highly compressed Interquartile Range (IQR), especially evident in the MSE, demonstrating that the vast majority of its runs converge to predictable, low-error outcomes regardless of reservoir initialization. While the Classical Linear model exhibits the widest core variance, it is important to note that initialization instability is not entirely eliminated in the advanced models; both the Quantum and Classical RBF readouts still exhibit some extreme outliers, with $R^2$ values occasionally dropping below 0.60 and MSE spiking above 0.70. However, while the Classical RBF readout successfully mitigates the broad IQR of the linear baseline, the Quantum configuration yields the tightest core error distribution. 

\subsection{Discussion}
The empirical results strongly validate the theoretical advantage of operating within the quantum dual space. In a standard classical ESN, if the random projection of the reservoir fails to linearly separate the temporal data, a linear Ridge readout fundamentally cannot recover an accurate prediction. While applying a classical non-linear approach, such as the RBF kernel, partially mitigates this issue by mapping data into a higher-dimensional space, the empirical distributions demonstrate that it still remains highly susceptible to the reservoir's initialization variance.

By modeling the feature map as a Quantum Game, the classical temporal states are instead mapped into a complex, highly entangled quantum Hilbert space. The quantum kernel evaluates the similarities between these states in a fundamentally different manner than classical distance-based kernels. By framing the feature encoding as interacting strategies upon a shared entangled state, the Quantum Kernel Ridge regression captures intricate temporal interference patterns, bypassing both the linear constraints of standard readouts and the representational limits of classical non-linear kernels.

Consequently, the proposed Quantum-Enhanced ESN yields superior forecasting accuracy for volatile solar energy generation. More importantly, it successfully smooths out the chaotic initialization instability that typically hinders classical Reservoir Computing, providing a robust predictive framework that neither the classical linear nor the classical RBF readouts could reliably achieve.

\section{Conclusions}
This work extends the framework in \cite{b9} by validating a quantum game-based kernel on highly volatile real-world data. Results highlight the circuit’s exceptional expressivity in embedding classical states for enhanced accuracy and stability. While our open-loop approach effectively addresses short-term grid management, longer horizons lacking real-time telemetry require a closed-loop, multi-step autoregressive framework. Since error accumulation inherently bounds closed-loop accuracy in volatile weather, future work will investigate entanglement effects and architectural adaptations to mitigate long-term errors.

\bibliographystyle{IEEEtran}
\bibliography{biblio}

\end{document}